\documentclass[conference]{IEEEtran}
\usepackage{graphicx,booktabs,array,amsmath,amssymb,url,cite}
\begin{document}

\title{Learning as You Compress: Neural Lossless\\Video Coding with Little or No Pretraining}
\author{\IEEEauthorblockN{Kimiyasu Morikawa}
\IEEEauthorblockA{Georgia Institute of Technology, Atlanta, GA, USA\\
The New York Public Library, New York, NY, USA\\
kimi@gatech.edu}}
\maketitle

\begin{abstract}
Learned lossless video coders use a probability model that is trained once and then frozen, so they lose efficiency when the video differs from the training data.
We study a simple alternative. The encoder and the decoder keep training the same pixel-domain model on the frames they have already coded, so no weights are sent or stored.
The model is a small multilayer perceptron with 1.03 million parameters.
On 13 full-resolution 1080p sequences, online adaptation makes the output smaller than the frozen model on every sequence.
The average size falls by 7.1\% on the seven UVG sequences and by 14.3\% on six animation and game sequences.
The adapted model is smaller than FFV1 on all 13 sequences, and on UVG it comes within 0.23 points of a published frozen model that is 29 times larger.
Pretraining turns out to be optional.
Started from random weights, the per-frame code length drops below that of the frozen pretrained model at frame 4 on camera content and at frame 13 on animation and game content.
Real bitstreams decode bit-exactly on the encoding machine but not on a different CPU, so this paper is a measurement study, not a deployable codec.
\end{abstract}

\section{Introduction}
Lossless video coding is used where the stored file must equal the source, for example for master copies in archives and post-production.
This paper asks one question about learned lossless video coders. How much is gained when the probability model keeps learning during coding?
We answer it with measurements.
We do not present a codec that is ready for use, and Section~\ref{sec:limits} lists what is missing.

Learned lossless coders reach strong compression by predicting a probability for each pixel value and feeding it to an arithmetic coder~\cite{witten1987}.
The recent NeuralLVC~\cite{neurallvc} reports 30.34\% of the raw size on UVG~\cite{uvg}, against 36.06\% and 36.61\% for lossless H.264 and H.265.
Like most learned coders, it trains its model offline and freezes it.
A frozen model has two costs.
It needs a large training set, and it works less well on content that the training set did not cover.

For data types other than video, coders often train their model during coding.
On text-based data, the general-purpose compressors NNCP~\cite{nncp} and cmix~\cite{cmix} train a model while they compress, and the decoder repeats the same training.
OSOA~\cite{osoa} applied the idea to learned image compression. It starts from a pretrained model and adapts it on the fly.
To our knowledge, nobody has tested this idea for lossless video with a neural pixel model (Table~\ref{tab:map}).
Video is a natural fit, because consecutive frames are similar and each coded frame is training data for the next one.

This paper makes that test. Our contributions are experimental:
\begin{table}[t]
\centering
\caption{Lossless coders whose model is updated while coding (online) or frozen. Italics: non-neural.}
\label{tab:map}
\footnotesize
\setlength{\tabcolsep}{4pt}
\begin{tabular}{@{}lll@{}}
\toprule
Data & Online & Frozen \\
\midrule
Text & NNCP~\cite{nncp}, cmix~\cite{cmix}, StateSMix~\cite{statesmix} & LLM-based~\cite{pmatic} \\
Images & OSOA~\cite{osoa} & SReC~\cite{srec}, DLPR~\cite{dlpr} \\
Video & \emph{FFV1}~\cite{ffv1}, \emph{Li \& Sayood}~\cite{li2007}, \textbf{ours} & NeuralLVC~\cite{neurallvc} \\
\bottomrule
\end{tabular}
\end{table}
\begin{itemize}
\item \textbf{Online adaptation helps on every sequence.} Adapting a pretrained model during coding reduces the code length on all 13 test sequences, by 7.1\% on UVG and by 14.3\% on animation and game content.
\item \textbf{Pretraining is optional.} A model that starts from random weights, with no training data, beats the frozen pretrained model on average over 100 frames. After frame 300 it is within 0.2\% of the pretrained online model.
\item \textbf{Adaptation keeps paying off with little memory.} Over 600 frames the saving over Fixed grows from 8.9\% to 10.5\%, and training on the last frame alone works as well as training on the last eight.
\item \textbf{The gain depends on content.} Against an adaptive linear predictor with the same context, the network saves 4.9\% on camera content and 23.4\% on animation and game content.
\end{itemize}
We also report where the method is weak. Files decode only on the machine that encoded them, coding is slow, there is no random access, and a scene cut costs a few frames.

\section{Related Work}
\textbf{Classical lossless video.} FFV1~\cite{ffv1} uses a median predictor and adaptive context coding. Lossless modes of H.264 and H.265 add motion compensation~\cite{x264,x265}. Li and Sayood~\cite{li2007} adapt a linear predictor on decoded data, using spatial, temporal and colour redundancy. None of these coders uses a neural network.

\textbf{Learned lossless coding.} For images, autoregressive pixel models~\cite{pixelcnn} and their successors give strong coders such as SReC~\cite{srec} and DLPR~\cite{dlpr}. For video, NeuralLVC~\cite{neurallvc} uses masked diffusion and temporal conditioning. It uses two models of 15.18 million parameters each and reports a coding time of 205 to 400 seconds per 1080p frame on a GPU. All of these models are frozen at coding time.

\textbf{Learning during compression.} NNCP~\cite{nncp} and cmix~\cite{cmix} update their models symbol by symbol. OSOA~\cite{osoa} adapts a pretrained generative image model during coding. Its basic form uses each batch for one update step, and a variant uses several steps per batch. It was evaluated on images only. StateSMix~\cite{statesmix} trains a small state-space model from scratch on text. A recent patent describes lockstep training for lossless compression in general terms~\cite{patent}. Keeping the encoder and the decoder numerically identical is a known difficulty~\cite{pmatic,mismatch}. We apply these ideas to video in the pixel domain and measure the gain.

\section{Method}
\begin{figure*}[t]
\centering
\includegraphics[width=\textwidth]{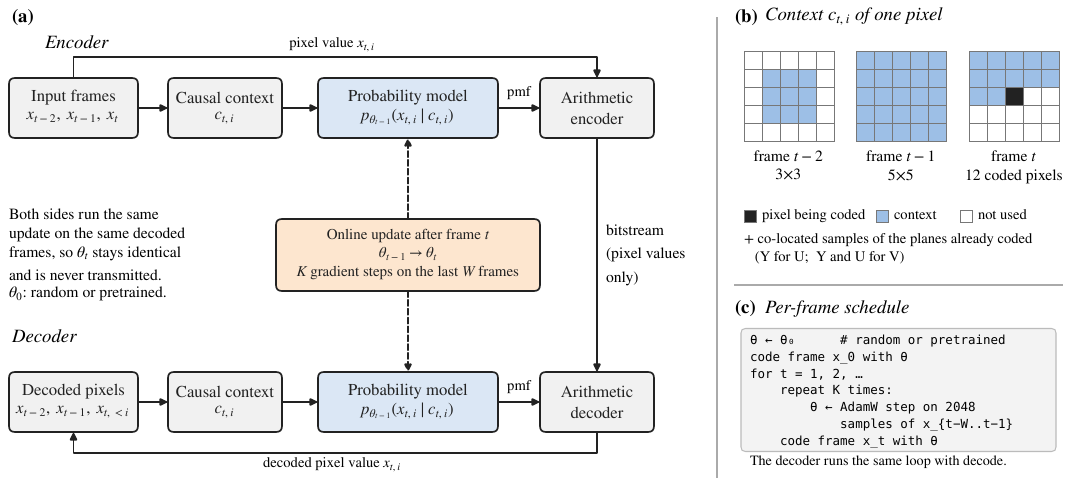}
\caption{Overview. (a) Encoder and decoder share a pixel-domain probability model and apply the same update after every frame, so the weights are never sent. (b) Causal context of one sample. (c) Per-frame schedule. We use $K=32$ and $W=8$.}
\label{fig:overview}
\end{figure*}

\subsection{Probability model}
The model gives each pixel value a probability for each of its 256 possible values, and the arithmetic coder turns these probabilities into bits.
The input is 8-bit YUV 4:2:0, that is, one brightness plane Y and two colour planes U and V at half width and half height. We code the planes of each frame in the order Y, U, V, without colour conversion or resizing.
Let $x_{t,i}$ be sample $i$ of frame $t$. We compute a baseline $m_{t,i}$ with the median edge detector of LOCO-I~\cite{loco}.
The model predicts a distribution over the 256 values of $(x_{t,i}-m_{t,i}) \bmod 256$.

The context $c_{t,i}$ holds 12 already coded samples of the current plane, a $5\times5$ window of the previous frame and a $3\times3$ window of the frame before it (Fig.~\ref{fig:overview}b).
Chroma planes also see the co-located samples of the planes coded earlier in the same frame.
All context values are given relative to the baseline.
Near the frame border, positions outside the frame take the baseline value, and the baseline itself uses only the neighbours that exist. On the first frames, missing earlier frames are set to zero and flagged as missing.

There is one model per plane. Each is a residual multilayer perceptron with width 256 and two residual blocks, followed by a 256-way softmax.
The three models have 1.03 million parameters in total.
The output layer starts at zero, so an untrained model costs 8 bits per sample.

\subsection{Online update}
Frame 0 is coded with the initial weights $\theta_0$. For Scratch these are random, so frame 0 costs 8 bits per sample, the same as storing it raw.
After frame $t$ is coded, both sides run $K=32$ steps of AdamW~\cite{adamw} on each model.
Each step uses 2048 samples drawn uniformly from the last $W=8$ coded frames.
The random seed depends only on the frame index and the plane.
The decoder has the same frames at that point, so it reaches the same weights.
Frame $t+1$ uses the updated weights.

We compare three settings.
\textbf{Fixed}: pretrained weights, no update.
\textbf{Online}: pretrained weights, updated with learning rate $3\times10^{-4}$.
\textbf{Scratch}: random weights, updated with learning rate $10^{-3}$, with no training data at all.

\subsection{Bitstream}
A 32-bit arithmetic coder writes each sample with the model distribution quantised to a total frequency of $2^{24}$.
Within a plane, samples with equal $x+3y$ form a wave. All samples of a wave have their context available and are evaluated in one batch.
The file holds a 70-byte header and the arithmetic code. It holds no weights.
The decoder must reproduce the encoder's floating-point results exactly. In this work both run the same code on the same machine with one thread. Section~\ref{sec:limits} returns to this point.

\section{Experiments}
\subsection{Setup}
\textbf{Test data.} We use the first 100 frames of the seven 1080p UVG sequences~\cite{uvg}, and 100 frames of six sequences from the Xiph collection~\cite{xiph}: the Sintel trailer and five game recordings (Minecraft, Hearthstone, Starcraft, CSGO, Witcher~3). We call the second group non-UVG. Ablations use $256\times256$ crops at three fixed positions per sequence, 39 crops in total.

\textbf{Pretraining data.} The pretrained model is trained for 60{,}000 steps on crops from other Xiph sequences and from YouTube-UGC~\cite{ytugc}. We exclude the gaming and animation categories, so the non-UVG group is out of distribution. No test sequence is in the training set.

\textbf{Baselines.} FFV1 (level 3, range coder, large context), lossless x264 and lossless x265, both with the veryslow preset. Every baseline file was decoded and compared with the source.

\textbf{Metric.} Compressed size as a percentage of the raw size, or bits per sample over all Y, U and V samples. For our models the tables give the ideal code length $\sum -\log_2 p$. Section~\ref{sec:real} shows that real files match it within 0.008\%.

All hyperparameters were fixed before coding the test sequences.

\subsection{Main result}
\begin{table}[t]
\centering
\caption{Full resolution, 100 frames. Compressed size in \% of raw (compression rate, lower is better). NeuralLVC is the value reported in~\cite{neurallvc}.}
\label{tab:main}
\setlength{\tabcolsep}{4pt}
\begin{tabular}{@{}lccc@{}}
\toprule
 & Params & UVG (7) & Non-UVG (6) \\
\midrule
\multicolumn{4}{@{}l}{\emph{Existing coders}} \\
FFV1 & -- & 34.41 & 22.33 \\
x264 lossless & -- & 36.06 & 18.22 \\
x265 lossless & -- & 36.61 & 18.88 \\
Best of the three, per sequence & -- & 34.28 & 17.98 \\
NeuralLVC~\cite{neurallvc} (pretrained, frozen) & 30.4M & 30.34 & n/a \\
\midrule
\multicolumn{4}{@{}l}{\emph{This work}} \\
Fixed (pretrained, frozen) & 1.03M & 32.90 & 19.71 \\
Scratch (no pretraining) & 1.03M & 31.76 & 19.06 \\
Online (pretrained) & 1.03M & \textbf{30.57} & \textbf{16.89} \\
\bottomrule
\end{tabular}
\end{table}
Online is smaller than Fixed on all 13 sequences. The group averages (Table~\ref{tab:main}) fall by 7.1\% on UVG and 14.3\% on non-UVG.
It is smaller than FFV1 on all 13 sequences and smaller than the best classical coder on 12.
The exception is Starcraft, where it is 5.7\% larger.
Fixed loses to FFV1 on three sequences (Jockey, Sintel, Minecraft).
Scratch beats Fixed on average in both groups, with no training data.

Our x264 and x265 averages on UVG (36.06 and 36.61) equal those reported in~\cite{neurallvc}, and FFV1 with default settings gives 35.77, also equal. We therefore believe the inputs match.
Online is then within 0.23 points of NeuralLVC with a model that is about 29 times smaller.
We could not run NeuralLVC ourselves, because we found no public code.

\subsection{How fast does the model adapt?}
\begin{figure}[t]
\centering
\includegraphics[width=\columnwidth]{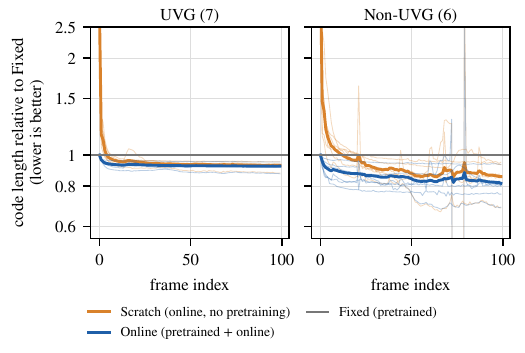}
\caption{Code length per frame relative to Fixed, full resolution. Thick lines pool all sequences of a group. Thin lines are single sequences.}
\label{fig:curves}
\end{figure}
Fig.~\ref{fig:curves} shows the code length of each frame relative to Fixed.
Online is below Fixed from the first frame after the first update, and stays below on every later frame of 12 sequences (97 of 99 frames on the Sintel trailer).
Scratch needs 8 bits per sample on frame 0. It crosses Fixed at frame 4 on UVG and frame 13 on non-UVG.
On non-UVG the ratio is still falling at frame 99 (0.817 for Online).
Counted from frame 0, the total code length of Scratch drops below that of Fixed by frame 48 on UVG and by frame 67 on non-UVG, pooled over each group. On three non-UVG sequences (the Sintel trailer, Starcraft and CSGO) it is still above Fixed at frame 99.

\textbf{Longer sequences.} We coded 600 frames of the central crop of six UVG sequences. ShakeNDry has only 300 frames and is left out here.
The saving of Online over Fixed does not fade. It is 8.9\% on frames 0 to 99 and 10.5\% on frames 450 to 599.
The benefit of pretraining does fade.
Scratch is 3.5\% larger than Online on the first 100 frames and less than 0.2\% larger on frames 300 to 449 and on frames 450 to 599. Its total code length drops below that of Fixed by frame 34.
For long sequences, pretraining is almost unnecessary.
The non-UVG sources could not be downloaded at the time of this test, so this result covers UVG only.

\subsection{What gives the gain?}
\label{sec:gain}
\begin{table}[t]
\centering
\caption{$256\times256$ crops, 100 frames, bits per sample.}
\label{tab:ablate}
\begin{tabular}{lcc}
\toprule
 & UVG (21) & Non-UVG (18) \\
\midrule
FFV1, smaller of default and level 3 & 2.837 & 2.049 \\
Adaptive linear, same context & 2.640 & 2.147 \\
Scratch & 2.510 & 1.644 \\
Fixed & 2.652 & 1.761 \\
Online & \textbf{2.430} & \textbf{1.473} \\
\midrule
Fixed, pretrained on UVG only & 2.613$^\ast$ & 2.789 \\
Online, pretrained on UVG only & 2.418$^\ast$ & 1.535 \\
\bottomrule
\multicolumn{3}{l}{\footnotesize $^\ast$ leave-one-out: the test sequence is not in the training set.}
\end{tabular}
\end{table}
\textbf{Network versus linear model.} To test what the learned network adds over a simpler model that would be easier to make deterministic, we built an adaptive linear coder with the same context, the same baseline and the same per-frame update. It fits a least-squares predictor on the last eight frames and codes the residual with adaptive context histograms. It already beats FFV1 by 6.9\% on UVG (Table~\ref{tab:ablate}), so adaptation alone is valuable. Scratch improves on it by 4.9\% on UVG and by 23.4\% on non-UVG, and wins on 38 of 39 crops. The two coders differ in both the predictor and the distribution model, so we do not attribute the gain to nonlinearity alone. The linear coder is our own untuned design. Stronger classical predictors exist~\cite{li2007}, and we did not implement them. On camera content, where the margin is 4.9\%, such a predictor could close the gap.

\begin{figure}[t]
\centering
\includegraphics[width=\columnwidth]{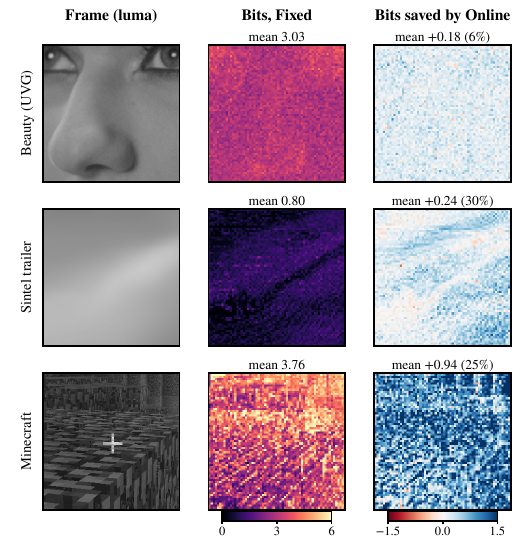}
\caption{Where the bits go: luma of frame 50 of three central crops, in bits per sample, averaged over $4\times4$ blocks. Sources: Beauty from UVG~\cite{uvg} (CC BY-NC 3.0); Sintel trailer \copyright{} copyright Blender Foundation \textbar{} www.sintel.org (CC BY 3.0); Minecraft from the Xiph collection~\cite{xiph} (public domain).}
\label{fig:bitmap}
\end{figure}

\textbf{Where the bits go.} Fig.~\ref{fig:bitmap} shows the code length of each sample on one frame, chosen in advance as frame 50. On Beauty, camera noise sets the cost, and Online saves a little almost everywhere (6\% of the luma bits). On the Sintel trailer and Minecraft it saves 30\% and 25\%. The savings follow the smooth gradients of the animation and cover most of the block textures of the game.

\textbf{Update schedule.} The settings closest to OSOA~\cite{osoa} use $W=1$, which trains only on the frame just coded. Table~\ref{tab:wk} varies the window $W$ (the number of recent frames used for training) and the number of steps $K$ for Online. With the default $W=8$ and $K=32$, Online beats Fixed on all 39 crops. The number of steps matters: $K=32$ saves 1.6 times (UVG) and 1.9 times (non-UVG) as much as $K=1$. Reusing older frames does not noticeably affect the result (with $K=32$, $W=1$ is 0.2\% to 0.4\% better than $W=8$). We keep $W=8$ in all other experiments. It was fixed before any test sequence was coded, switching to $W=1$ now would mean tuning on the test set, and the difference is small. Our update is therefore close to the multi-step variant of OSOA. What differs is the setting: video, a spatio-temporal pixel context, and a model that also works without pretraining.

\begin{table}[t]
\centering
\caption{Update schedule for Online on crops: bits per sample, and saving over Fixed in brackets.}
\label{tab:wk}
\begin{tabular}{cccc}
\toprule
$W$ & $K$ & UVG (21) & Non-UVG (18) \\
\midrule
\multicolumn{2}{c}{Fixed} & 2.652 & 1.761 \\
1 & 1 & 2.507 (5.5\%) & 1.605 (8.8\%) \\
8 & 1 & 2.510 (5.4\%) & 1.608 (8.7\%) \\
1 & 32 & 2.424 (8.6\%) & 1.468 (16.7\%) \\
8 & 32 & 2.430 (8.4\%) & 1.473 (16.3\%) \\
\bottomrule
\end{tabular}
\end{table}

\textbf{Narrow pretraining.} When the model is pretrained on UVG only (for 30{,}000 steps), Fixed collapses on non-UVG (2.789, worse than FFV1 on 15 of 18 crops). Online repairs this (1.535). Online adaptation therefore reduces the dependence on the choice of training data. Three random seeds for the online updates change this average by less than 0.02\%.

\textbf{General-purpose online compressors.} We fed the raw bytes of the central crop to NNCP and cmix, which learn while compressing but know nothing about images. On 30 frames of all 13 sequences, NNCP needs 40.05\% (UVG) and 36.30\% (non-UVG) of the raw size, against 34.63\% and 33.37\% for Scratch. cmix is stronger but takes four to five hours per crop, so we ran it on 100 frames of four sequences. There cmix and Scratch tie at 26.96\%, and Online needs 25.56\% and is smaller than cmix on all four.

\subsection{Scene changes}
\begin{figure}[t]
\centering
\includegraphics[width=\columnwidth]{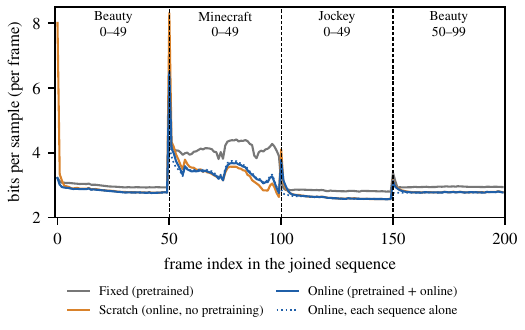}
\caption{Four segments from three sequences joined into one. Dotted: Online on each sequence coded alone.}
\label{fig:switch}
\end{figure}
The model learns from the frames it has just coded, so it should do poorly right after a scene cut or another sudden change of content.
We joined 50-frame segments of Beauty, Minecraft, Jockey and Beauty again (later frames) into one 200-frame crop sequence (Fig.~\ref{fig:switch}).
On the first frame after a cut, Online is worse than Fixed in two of three cases (6.49 against 4.41 bits per sample at the Minecraft cut).
It is below Fixed again from the second or the fourth frame after the cut. This fast recovery agrees with Section~\ref{sec:gain}, where older frames in the window added little.
Over a whole segment, Online costs 0.7\% to 1.5\% more than when the sequence is coded alone, and 5.6\% to 16\% less than Fixed.
From the second segment on, Scratch is within 0.3\% of Online, because the earlier segments act as pretraining.
This is one ordering and one crop position.

\subsection{Real bitstreams}
\label{sec:real}
We coded four $256\times256$, 100-frame crops: Beauty and Jockey with Scratch (width 128), Beauty and the Sintel trailer with Online.
A separate process decoded each file, and the SHA-256 of the output equals that of the source.
The files are 0.002\% to 0.008\% larger than the ideal code length.
At full resolution we coded all 100 frames of Beauty and of the Sintel trailer with Online. Both files decode correctly. They take 40.12\% and 7.39\% of the raw size, 0.0006\% and 0.0035\% above the ideal code length.

\section{Limitations}
\label{sec:limits}
\textbf{Speed.} The coder trains after every frame, and decoding costs as much as encoding. Our arithmetic coder is written in Rust and matches a Python reference bit for bit. On an NVIDIA A10 GPU, a 1080p frame takes 37 seconds to encode and 33 seconds to decode (first five frames of Beauty). NeuralLVC reports 205 to 400 seconds per 1080p frame on an NVIDIA GH200~\cite{neurallvc}. The GPUs and implementations differ, so this is not a controlled comparison. Both are far from practical speed. On a low-end CPU, our coder needs about 60 seconds per frame with one thread, and lossless x265 encodes a frame in about 3 seconds. For now, the method suits uses such as long-term archiving, where extra computation is acceptable to save storage, once the determinism problem below is solved.

\textbf{Random access.} The decoder must start from the first frame. Resetting the model at fixed intervals, for example every second, would allow seeking, at an unmeasured cost.

\textbf{Determinism.} Encoder and decoder must compute identical probabilities. This holds on one machine with one thread. It does not hold across machines. A file encoded on one CPU and decoded on a different CPU, with the same software versions, was correct only for frame 0 and diverged from frame 1. Deployment needs integer arithmetic for inference and training, or mismatch-tolerant coding~\cite{pmatic,mismatch}.

\textbf{Evaluation.} Most sequences have 100 frames, and real files were checked on only four crops and two full-resolution sequences.

\section{Conclusion}
Training a small pixel model during coding is a simple way to make learned lossless video coding robust to content.
It reduced the code length on all 13 sequences, worked with no pretraining, and brought a 1.03-million-parameter network close to a much larger frozen model.
The gain of the network over an adaptive linear model is modest on camera content and large on animation and game content.
These are measurements, not a usable codec. The main open problems are cross-platform determinism, speed and random access.

\section*{Acknowledgment}
The original idea and the outline of this paper are the author's. Claude (Anthropic) was used to assist with writing the text from this outline, and for coding and for producing the figures and tables.

\bibliographystyle{IEEEtran}
\bibliography{refs}
\end{document}